\documentclass[11pt]{article}
\usepackage{neurips_preprint}
\usepackage{fontawesome5}

\title{{\Large TickSSM 4: Bounded-Drive Oscillatory State Space Models}\\[-2pt]{\Large for Full Limit Order Book Microstructure Forecasting}}

\author{
  Anubhav Pandey \\
  Indian Institute of Technology Delhi \\
  \texttt{anubhavpandey.iitd@gmail.com} \\[7pt]
  {\small
  \href{https://github.com/koderAP/tickssm-4}{\raisebox{-0.04em}{\faGithub}\ \texttt{github.com/koderAP/tickssm-4}}
  \quad$\vert$\quad
  \href{https://huggingface.co/collections/koderAP/tickssm-4-6b33ed20b4cfd3cb0cd662ef}{\raisebox{-0.18em}{\includegraphics[height=1.08em]{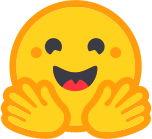}}\ \texttt{hf.co/collections/koderAP/tickssm-4}}}
}

\begin{document}
\maketitle
\thispagestyle{firstpage}

\begin{abstract}
Trade-only continuous-time state space models (SSMs) offer $O(1)$ streaming memory on irregular financial streams but miss multi-level limit order book (LOB) liquidity, oscillatory order-flow dynamics, bounded unseen-asset stability, and spread-crossing execution realism. We introduce \textbf{TickSSM 4}, a compact L2+trade model family (\textbf{Nano} (178.6K), \textbf{Micro} (389.0K), and \textbf{Base} (1.43M) requiring 11.4 to 72.0\,KB of $O(1)$ FP32 state), built around four components: a scale-invariant 10-level L2 + book-delta ($\Delta B_t$) spatial encoder; a \textbf{Bounded-Drive Oscillatory ZOH} block pairing real exponential and $2{\times}2$ damped rotary complex modes under a convex $\tanh$ drive that provably guarantees $|s_t^{(r)}| \le 1$ and $\|z_t^{(c)}\|_2 \le \sqrt{2}$ (cutting unseen-asset peak state norm $10.1\times$ from $9.63$ to $0.96$); a residual hybrid GRU with exact Log-HAR anchoring; and an execution-aware multi-horizon head accelerated by fused FP32 Triton kernels ($21\times$ to $52\times$ faster than PyTorch loops, $0.00$ carry error). On 3.53M Near-OOT events (Jun 2025, unseen \texttt{DOGE}/\texttt{XRP}), all three tiers beat \texttt{HAR-L2}, 74-feature \texttt{LightGBM-L2} ($+670.8$\,bps), \texttt{Ridge-L2}, frozen 3.54M \texttt{TickSSM 3} ($-554.7$\,bps), and matched \texttt{DeepLOB-GRU} ($+782.0$\,bps; 3-seed $+739.8\pm 96.1$\,bps) on 60s net-of-spread PnL, reaching $+1{,}015.0$\,bps (\texttt{Base}) and $+992.1$\,bps (\texttt{Nano} INT8, $+627.9$\,bps even at $1{,}000$\,ms entry delay and $7.4\sigma$ above a 50-shuffle null). Under 4 to 6 month Far-OOT stress (8.37M events, unseen \texttt{SUI}/\texttt{AVAX}), every baseline turns negative ($-398$ to $-813$\,bps) while \texttt{TickSSM 4 Base} INT8 stays profitable up to $1{,}000$\,ms latency ($+344.4$\,bps at $0$\,ms, $+31.9$\,bps at $1{,}000$\,ms, QLIKE $0.210$). Beyond crypto, \texttt{TickSSM 4} achieves $77.8\% / 85.2\% / 89.4\%$ test Macro-F1 on the \textbf{FI-2010} 10-level Nasdaq Nordic equity LOB benchmark ($+4.5$ to $+6.7$\,pp over matched \texttt{DeepLOB-GRU}), transfers zero-shot to US equities (NASDAQ ITCH, $+0.453$ VolIC, $0.573$ QLIKE), FX ($+0.833$), Gold ($+0.476$), and Polymarket CLOBs, and hits $+0.816$ pooled VolIC and $0.346$ QLIKE on 21-month OOT 60-day \texttt{SUIUSDT}.
\end{abstract}

\section{Introduction}
\label{sec:intro}

Electronic limit order books (LOBs) emit tens to hundreds of thousands of asynchronous quote updates, cancellations, and market trades per second. Modeling these streams jointly across sub-minute to multi-minute horizons ($1\text{s}$ to $300\text{s}$) requires simultaneously resolving three challenges: \emph{spatial} liquidity geometry across price levels \citep{cont2014ofi,xu2018multi,zhang2019deeplob}, \emph{irregular continuous-time} arrival dynamics with heavy-tailed inter-event gaps $\Delta t_t$ \citep{bacry2015hawkes,gu2022s4,gu2023mamba}, and \emph{execution realism} where a strategy must clear the live bid-ask spread to generate positive realized edge \citep{avellaneda2008high,kolm2023deep}.

Recent continuous-time selective state space models such as \textbf{TickSSM 3} \citep{pandey2026tickssm3} demonstrated that $O(1)$-state zero-order-hold (ZOH) recurrences can process raw trade tapes across multi-month out-of-time (OOT) horizons without quadratic attention caches. However, rigorous empirical evaluation reveals four structural limitations of trade-only real-ZOH SSMs:
\begin{enumerate}
  \item \textbf{L1 Trade-Only Blindness:} Observing only executed trades ignores 10-level resting depth, queue replenishment, and multi-level order-flow imbalance (ML-OFI), causing trade-only models to lag modern LOB architectures and tabular GBDTs on short-horizon return and volatility forecasting.
  \item \textbf{Real-Only Monotonic Decay:} Diagonal real ZOH eigenvalues $a_t = e^{-\Delta_t A} \in (0,1)$ act purely as low-pass exponential smoothers. They cannot natively represent underdamped oscillatory microstructure phenomena such as bid-ask bounce, liquidity-replenishment cycles, or mean-reverting order-flow waves \citep{orvieto2023lru}.
  \item \textbf{Unbounded Out-of-Distribution State Drift:} When an unbounded linear SSM drive $\omega_t u_t B_t$ encounters an unseen asset with wider spreads or heavier return tails (e.g., transferring from \texttt{BTC}/\texttt{ETH}/\texttt{SOL} to unseen \texttt{DOGE}/\texttt{XRP}/\texttt{SUI}/\texttt{AVAX}), hidden-state magnitudes can spike by nearly an order of magnitude (we measure $9.63\times$ Layer-0 state blowup on \texttt{DOGEUSDT}), severely degrading cross-asset generalization.
  \item \textbf{Gross-Return vs.\ Executable Payoff Mismatch:} Training on mid-to-mid returns $\operatorname{ret}_h$ rewards predicting $0.2$\,bps moves that lose money after crossing a $0.8$\,bps bid-ask spread. Indeed, when we evaluate frozen 3.54M \texttt{TickSSM 3} on full L2+trade test streams, always-in gross-sign execution loses $-554.7$\,bps (Near-OOT) and $-422.6$\,bps (Far-OOT).
\end{enumerate}

In this paper, we present \textbf{TickSSM 4}, a compact family of bounded-drive oscillatory state space models (\textbf{Nano} 178.6K, \textbf{Micro} 389.0K, \textbf{Base} 1.43M) engineered from first principles for full L2 order-book and trade streams. Our main contributions are:
\begin{itemize}
  \item \textbf{Unified L2+Trade Scale-Invariant Representation \& Spatial Encoder (Sec.~\ref{sec:method}):} A packed 10-level L2 snapshot and instantaneous book-delta ($\Delta B_t = B_t - B_{t-1}$) tensor fused with 34 strictly causal $O(1)$ microstructure and multi-level OFI features, encoded via a 2-layer convolutional spatial encoder with softmax level attention and an exact L1 skip connection.
  \item \textbf{Bounded-Drive Oscillatory ZOH with Provable BIBO Stability (Sec.~\ref{sec:zoh}):} We pair real exponential ZOH modes with $2{\times}2$ damped rotary complex ZOH modes under a convex $\tanh$-bounded input drive and adaptive physical-vs-event clock gate. Proposition~\ref{prop:bibo} proves that every real state stays strictly inside $[-1,1]$ and every complex state pair stays inside the disk $\|z_t^{(c)}\|_2 \le \sqrt{2}$ for arbitrarily long streams ($T \to \infty$), eliminating unseen-asset state drift ($9.63 \to 0.96$ peak Layer-0 norm on \texttt{DOGEUSDT}).
  \item \textbf{Fused FP32 Triton Real + Complex ZOH Kernels (Sec.~\ref{sec:triton}):} Custom forward and exact backward Triton kernels for both real and $2{\times}2$ rotary complex recurrences with bit-exact chunk-boundary state carry ($0.00$ carry error), achieving $21.0\times$ to $51.9\times$ speedups over PyTorch scans across $T \in \{128,\dots,2048\}$ and up to $447.9\text{k}$ ticks/s on a single NVIDIA A40 GPU.
  \item \textbf{Comprehensive Multi-Regime \& Multi-Family Evaluation (Sec.~\ref{sec:exp}):} Across 11.9M strictly OOT L2+trade events (Jun 2025 Near-OOT + Aug/Oct 2025 4 to 6 month Far-OOT with unseen assets) and a 21-month OOT 60-day continuous \texttt{SUIUSDT} benchmark, TickSSM 4 decisively outperforms \texttt{HAR-L2}, 74-feature \texttt{LightGBM-L2}, \texttt{Ridge-L2}, frozen 3.54M \texttt{TickSSM 3}, and a matched \texttt{DeepLOB-GRU} ($\Delta B_t$) baseline. Controlled 1-factor ablations and 3-seed evaluations isolate the exact contribution of every architectural component.
\end{itemize}

\section{Related Work}
\label{sec:related}

\paragraph{Limit Order Book Microstructure Modeling.}
Classical market microstructure literature establishes that multi-level order-flow imbalance (OFI) and queue depth govern short-horizon price impact \citep{cont2014ofi,xu2018multi}, while Heterogeneous Autoregressive (HAR) models \citep{corsi2009har} evaluated under Patton's QLIKE loss \citep{patton2011qlike} remain formidable baselines for realized volatility. Deep learning for LOBs began with CNN-LSTM hybrids such as DeepLOB \citep{zhang2019deeplob}, bilinear temporal attention networks (BiN-CTABL) \citep{tran2021binctabl}, and deep OFI encoders \citep{kolm2023deep}, followed by Transformer architectures including TransLOB \citep{wallbridge2020translob}, Axial-LOB \citep{kisiel2022axiallob}, and dual-attention TLOB \citep{berti2025tlob}, commonly benchmarked on FI-2010 \citep{ntakaris2018fi2010} and universal equity price formation \citep{sirignano2019universal}. Unlike fixed-window LOB Transformers whose KV-cache scales with lookback length $W$ and that operate on discrete event indices, TickSSM 4 maintains $O(1)$ continuous-time recurrent state (11.4 to 72.0\,KB FP32) conditioned directly on physical inter-arrival time $\Delta t_t$ and jointly optimizes multi-horizon volatility, return, jump, and spread-crossing net payoffs.

\paragraph{State Space Models \& Hybrid Recurrences.}
Structured state space models, including S4 \citep{gu2022s4}, diagonal S4D \citep{gu2022s4d}, S5 \citep{smith2023s5}, Linear Recurrent Units (LRU) \citep{orvieto2023lru}, Mamba \citep{gu2023mamba}, and Mamba-2 \citep{dao2024mamba2}, achieve linear-time sequence modeling with recurrent $O(1)$ inference. Hybrid architectures such as Griffin \citep{de2024griffin} show that pairing gated linear recurrences with local nonlinear mixing outperforms pure recurrences. General time-series foundation models such as Chronos \citep{ansari2024chronos}, TimesFM \citep{das2024timesfm}, and Moirai \citep{woo2024moirai} target regular macro/hourly grids rather than microsecond asynchronous LOB streams. TickSSM 3 \citep{pandey2026tickssm3} introduced continuous-time ZOH SSMs for trade tapes; TickSSM 4 extends this paradigm to full 10-level L2 order books with complex rotary modes, provably bounded convex drives, residual GRU mixing, and execution-aware heads.

\section{TickSSM 4 Architecture}
\label{sec:method}

\begin{figure}[t]
  \centering
  \includegraphics[width=\textwidth]{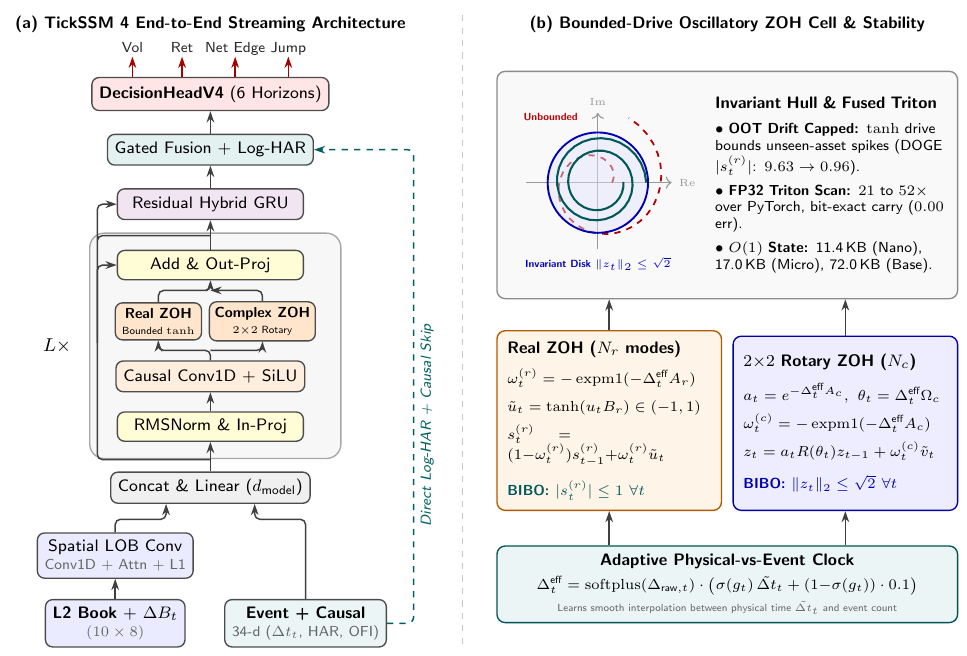}
  \caption{\textbf{TickSSM 4 architecture and bounded-drive oscillatory cell.} \textbf{(a)} End-to-end streaming flow from 10-level scale-invariant L2 snapshots + book deltas ($\Delta B_t$) and 34-d event/causal features through \texttt{SpatialLOBEncoder}, $L$ stacked \texttt{OscillatoryZOHBlock} layers, one residual hybrid GRU, and \texttt{DecisionHeadV4} with a direct Log-HAR + causal skip. \textbf{(b)} Adaptive physical-vs-event clock feeding parallel real exponential ZOH and $2{\times}2$ damped rotary complex ZOH branches with $\tanh$-bounded drives that confine every state to an invariant convex hull ($|s_t^{(r)}|\le 1$, $\|z_t^{(c)}\|_2\le\sqrt{2}$).}
  \label{fig:arch}
\end{figure}

Figure~\ref{fig:arch} presents the complete TickSSM 4 streaming pipeline (Panel~a) and zoomed Bounded-Drive Oscillatory ZOH cell (Panel~b). At each asynchronous exchange event $t$ (either an L2 book snapshot update or an executed trade) with timestamp $\tau_t$ and physical inter-arrival gap $\Delta t_t = \max(\tau_t - \tau_{t-1}, 10^{-6})$\,s, the model ingests a scale-invariant 10-level book tensor $B_t \in \mathbb{R}^{10\times 4}$, its instantaneous book delta $\Delta B_t = B_t - B_{t-1}$, and a 34-dimensional vector $x_t$ combining 10 core event descriptors and 24 strictly causal $O(1)$ streaming microstructure features.

\subsection{Scale-Invariant L2+Trade Schema \& Spatial LOB Encoder}
\label{sec:lob}

To enable zero-shot cross-asset transfer across symbols spanning four orders of magnitude in nominal price (from \texttt{BTCUSDT} at $\$10^5$ to \texttt{DOGEUSDT} at $\$0.15$), each 10-level L2 snapshot $B_t \in \mathbb{R}^{10\times 4}$ encodes:
\begin{equation}
  B_t[k,:] = \Big[\operatorname{arcsinh}\!\Big(\tfrac{p_k^{\text{ask}} - m_t}{m_t}\cdot 10^4\Big),\;
                  \operatorname{arcsinh}\!\Big(\tfrac{m_t - p_k^{\text{bid}}}{m_t}\cdot 10^4\Big),\;
                  \tilde{v}_k^{\text{ask}},\; \tilde{v}_k^{\text{bid}}\Big],
\end{equation}
where $m_t = \frac{1}{2}(p_0^{\text{bid}} + p_0^{\text{ask}})$ is mid-price and $\tilde{v}_k = \log(1+v_k) - \frac{1}{20}\sum_{j=0}^{9}(\log(1+v_j^{\text{ask}}) + \log(1+v_j^{\text{bid}}))$ is log-depth centered per snapshot. Stacking $B_t$ with its instantaneous difference $\Delta B_t = B_t - B_{t-1}$ yields an 8-channel spatial tensor $Z_t \in \mathbb{R}^{10\times 8}$ that exposes queue additions, cancellations, and level sweeps directly to the spatial encoder.

\texttt{SpatialLOBEncoder} processes $Z_t$ along the $K=10$ depth axis with two standard (\texttt{groups=1}) 1D convolutions (kernel size 3, SiLU activation, residual connection on the second convolution), aggregates across levels via learned softmax level attention, and concatenates the post-convolution L1 embedding ($h_t[:,0,:] \in \mathbb{R}^{d_{\text{lob}}}$) before projecting to $d_{\text{lob}}$. This embedding is concatenated with the 34-d scalar vector (which includes multi-scale realized volatilities $\text{rv}_{\{1,5,30,300\}\text{s}}$, arrival rates, trade OFI, multi-level Cont-Kukanov-Stoikov book OFI across L1/L3/L5/L10, book slope, 30s EWMA spread, and a causal warmup fraction $\min(1, t_{\text{elapsed}}/300)$) and linearly projected to $d_{\text{model}}$. For cross-asset scale invariance, raw multi-level book OFI is normalized by a single positive shard-median top-of-book depth scalar (identical across all models, carrying zero directional information, and verified by our 50-shuffle permutation test in Sec.~\ref{sec:robustness}).

\subsection{Bounded-Drive Oscillatory ZOH Backbone \& Hybrid GRU}
\label{sec:zoh}

Each of the $L$ \texttt{OscillatoryZOHBlock} layers applies RMSNorm \citep{zhang2019rmsnorm}, input expansion ($2\,d_{\text{model}}$) with a gated SiLU branch, a causal depth-wise Conv1D ($k=4$), and an \textbf{adaptive physical-vs-event clock}:
\begin{equation}
  \Delta_t^{\text{eff}} = \operatorname{softplus}(\Delta_{\text{raw},t})\cdot\big(\sigma(g_t)\,\tilde{\Delta t}_t + (1 - \sigma(g_t))\cdot 0.1\big),
  \label{eq:clock}
\end{equation}
where $\tilde{\Delta t}_t = \operatorname{clip}(\Delta t_t, 10^{-6}, 60)$\,s and $\sigma(g_t) \in (0,1)$ is a learned per-channel input gate that smoothly interpolates between pure physical wall-clock time ($\sigma(g_t)\to 1$) and constant event-count clocking ($\sigma(g_t)\to 0$).

The expanded representation $u_t \in \mathbb{R}^D$ drives $N_r$ real exponential modes and $N_c$ conjugate complex rotary pairs ($N = N_r + 2N_c$) per channel. Using cancellation-free step weights $\omega_t^{(r)} = -\operatorname{expm1}(-\Delta_t^{\text{eff}} A_r) \in (0,1)$ and $\omega_t^{(c)} = -\operatorname{expm1}(-\Delta_t^{\text{eff}} A_c) \in (0,1)$ (with decay rates $A_r, A_c \ge A_{\min} > 0$ and strictly positive frequencies $\Omega_c = \exp(\log\Omega_c) > 0$), the \textbf{Bounded-Drive Real ZOH} and \textbf{$2{\times}2$ Rotary-Damped Complex ZOH} recurrences are:
\begin{align}
  s_t^{(r)} &= \big(1 - \omega_t^{(r)}\big)\, s_{t-1}^{(r)} + \omega_t^{(r)}\, \tanh(u_t B_{r,t}), \label{eq:real_zoh} \\
  z_t^{(c)} &= e^{-\Delta_t^{\text{eff}} A_c}\, R(\theta_t)\, z_{t-1}^{(c)} + \omega_t^{(c)}\, \tanh(v_t), \qquad
  R(\theta_t) = \begin{pmatrix} \cos\theta_t & -\sin\theta_t \\ \sin\theta_t & \cos\theta_t \end{pmatrix},
  \label{eq:complex_zoh}
\end{align}
where $\theta_t = \Delta_t^{\text{eff}} \Omega_c$ and $v_t = (u_t B_{c,\text{re},t},\; u_t B_{c,\text{im},t})^\top \in \mathbb{R}^2$. Equation~\eqref{eq:complex_zoh} uses a decoupled scalar step $\omega_t^{(c)}$ paired with an orthogonal rotation $R(\theta_t)$ (a rotary-damped ZOH discretization that preserves exact unit-norm rotation and matches the real branch's convex contraction).

\begin{proposition}[Bounded-Input Bounded-Output Invariance]
\label{prop:bibo}
Assume zero initial state $s_0^{(r)} = 0$, $z_0^{(c)} = \mathbf{0}$, and $\Delta_t^{\text{eff}} > 0$, $A_r, A_c > 0$ for all $t \ge 1$. Under the bounded-drive recurrences \eqref{eq:real_zoh} to \eqref{eq:complex_zoh}, for any arbitrary unbounded input sequence $\{u_t\}_{t=1}^\infty$ and any stream length $T \to \infty$:
\begin{equation}
  |s_t^{(r)}| \le 1 \qquad\text{and}\qquad \|z_t^{(c)}\|_2 \le \sqrt{2} \qquad \forall t \ge 0.
\end{equation}
\end{proposition}
\begin{proof}
Since $\omega_t^{(r)} = 1 - e^{-\Delta_t^{\text{eff}} A_r} \in (0,1)$ and $|\tanh(u_t B_{r,t})| < 1$, induction on \eqref{eq:real_zoh} gives $|s_t^{(r)}| \le (1-\omega_t^{(r)})|s_{t-1}^{(r)}| + \omega_t^{(r)} \cdot 1 \le 1$. For the $2{\times}2$ complex pair, $R(\theta_t)$ is orthogonal ($\|R(\theta_t) z\|_2 = \|z\|_2$) and each coordinate of $\tanh(v_t)$ lies in $(-1,1)$, so $\|\tanh(v_t)\|_2 < \sqrt{2}$. Taking Euclidean norms in \eqref{eq:complex_zoh} with $a_t = e^{-\Delta_t^{\text{eff}} A_c} = 1 - \omega_t^{(c)} \in (0,1)$ gives $\|z_t^{(c)}\|_2 \le (1 - \omega_t^{(c)})\|z_{t-1}^{(c)}\|_2 + \omega_t^{(c)}\sqrt{2} \le \sqrt{2}$ by induction.
\end{proof}

\paragraph{Residual Hybrid GRU.}
Following \citet{de2024griffin}, we place a single pre-normalized residual GRU layer \citep{cho2014gru} atop the $L$ oscillatory ZOH blocks. While diagonal ZOH blocks excel at long-horizon multi-scale physical-time memory, the single hybrid GRU provides nonlinear cross-channel state mixing for sharp microstructure regime transitions while retaining $O(1)$ per-tick state.

\subsection{Execution-Aware Multi-Horizon Head \& Training Objective}
\label{sec:head}

\texttt{DecisionHeadV4} fuses the backbone output $h_t$ with a gated skip from the 24 causal microstructure features and emits 6-horizon ($h \in \{1, 5, 15, 30, 60, 300\}$\,s) forecasts:
\begin{itemize}
  \item \textbf{Exact Log-HAR Residual Volatility Anchor:} Rather than predicting raw volatility from scratch, we anchor log-volatility directly to the causal HAR baseline via $\log(1+\hat{\sigma}_{t,h}) = \log(1+\sigma^{\text{HAR}}_{t,h}) + 2\tanh(\delta_{t,h}/2)$ and enforce non-decreasing monotonicity across horizons via cumulative maximum (\texttt{cummax}) in log-volatility space. This eliminates cold-start calibration spikes on unseen symbols.
  \item \textbf{Mid-Return, Executable Spread-Crossing Edge, OFI, and Jump:} Alongside mid-to-mid return $\hat{r}_{t,h}$ and jump probability $\hat{p}^{\text{jmp}}_{t,h}$, the head directly predicts executable spread-crossing payoffs for entering at the live ask or bid:
  \begin{equation}
    y^{\text{long}}_{t,h} = \frac{p^{\text{bid}}_{t+h} - p^{\text{ask}}_t}{m_t}\cdot 10^4, \qquad
    y^{\text{short}}_{t,h} = \frac{p^{\text{bid}}_t - p^{\text{ask}}_{t+h}}{m_t}\cdot 10^4.
  \end{equation}
  A trade is triggered at decision bucket $t$ only if $\max(\hat{y}^{\text{long}}_{t,h}, \hat{y}^{\text{short}}_{t,h}) > \tau$ (default $\tau = 0$\,bps), choosing the side with strictly larger predicted net edge and abstaining otherwise.
\end{itemize}

The multi-task loss combines capped Patton's QLIKE \citep{patton2011qlike} ($\text{cap}=20$), Huber log-volatility loss, $\operatorname{arcsinh}$-transformed Smooth-L1 loss on returns and executable net payoffs, batch Pearson correlation loss on log-volatility and returns, MSE on OFI, and class-weighted binary cross-entropy ($\text{pos\_weight}=6.0$) on tail jumps. Models are trained with AdamW, cosine LR decay, and exponential moving average (EMA, decay $0.995$) weights. For compact deployment, we also evaluate optional 600-step straight-through estimator (STE) per-channel INT8 quantization-aware training (QAT) \citep{jacob2018quantization} on all linear layers while keeping ZOH state accumulation in FP32.

\subsection{Fused FP32 Triton Real + Complex ZOH Kernels}
\label{sec:triton}

Naive PyTorch sequential loops over $T \in [512, 2048]$ launch thousands of tiny elementwise kernels, bottlenecking both training and batched sequence inference. We implement custom fused FP32 Triton \citep{tillet2019triton} forward and exact backward kernels for both \eqref{eq:real_zoh} and \eqref{eq:complex_zoh} (\texttt{triton\_real\_zoh\_scan}, \texttt{triton\_complex\_zoh\_scan}). Each Triton program parallelizes across $(B, D, N)$ blocks and keeps the running state register $h$ on-chip across all $T$ steps, avoiding $T$ kernel launches and repeated HBM reloads while writing each step's output once for downstream projections and slicing $s_{:,T-1}$ for bit-exact chunked streaming via optional \texttt{h\_init}. Unit tests on NVIDIA A40 verify numerical parity against FP32 PyTorch within $9.54\times 10^{-7}$ (forward), $\le 5.72\times 10^{-6}$ (backward), and $0.00$ across chunk-carry boundaries.

\section{Experiments}
\label{sec:exp}

\subsection{Datasets, Zero-Leakage Splits, and Baselines}
\label{sec:setup}

\paragraph{L2+Trade Binance-Futures Benchmark (21.3M Events Total).}
Using public Tardis 1st-of-month Binance-Futures \texttt{book\_snapshot\_25} (top 10 levels) merged chronologically at microsecond resolution with \texttt{trades}, we construct three strictly zero-overlap temporal partitions:
\begin{itemize}
  \item \textbf{Training (12 shards, 9.4M events, 35,972 windows):} \texttt{BTCUSDT}, \texttt{ETHUSDT}, \texttt{SOLUSDT} on Jan 1, Feb 1, Mar 1, and Apr 1, 2025.
  \item \textbf{Near-OOT Test (5 shards, 3.53M events):} Jun 1, 2025 across seen \texttt{BTC}/\texttt{ETH}/\texttt{SOL} and \emph{unseen zero-shot} \texttt{DOGEUSDT*} and \texttt{XRPUSDT*}.
  \item \textbf{4 to 6 Month Far-OOT Stress Test (10 shards, 8.37M events):} Aug 1 and Oct 1, 2025 across \texttt{BTC}/\texttt{ETH}/\texttt{SOL} and \emph{unseen zero-shot} \texttt{SUIUSDT*} and \texttt{AVAXUSDT*}.
\end{itemize}
All evaluations use non-overlapping wall-clock decision buckets after a 60s warmup. Uncertainty on Near-OOT headline metrics is quantified via 1-hour contiguous block-bootstrap 95\% confidence intervals (1,000 resamples) and 3-seed \texttt{Nano} runs (seeds $\{42, 123, 456\}$).

\paragraph{Classic 60-Day Continuous \texttt{SUIUSDT} Benchmark (21 Months OOT).}
To benchmark directly against published \texttt{TickSSM 3} \citep{pandey2026tickssm3}, \texttt{HAR}, and \texttt{LightGBM} numbers on long-horizon unseen-asset trade streams, we also train L1 trade-only variants of \texttt{TickSSM 4 Nano} (172.7K) and \texttt{Base} (1.41M) on the exact same Jan 6 to 10, 2025 crypto trade shards and evaluate continuously over 60 consecutive days of unseen \texttt{SUIUSDT} (Oct 14 to Dec 12, 2026; 21 months OOT).

\paragraph{Model Families \& Baselines.}
We compare all three TickSSM 4 tiers (\textbf{Nano} (178.6K, $d{=}64, L{=}2, N_r{=}4, N_c{=}2$, 11.4\,KB full FP32 state), \textbf{Micro} (389.0K, $d{=}96, L{=}2, N_r{=}4, N_c{=}2$, 17.0\,KB state), and \textbf{Base} (1.43M, $d{=}160, L{=}3, N_r{=}8, N_c{=}4$, 72.0\,KB state) in both FP32 and INT8 QAT) against five distinct model families trained on the identical 12-shard window: (1) \textbf{HAR-L2} \citep{corsi2009har} (econometric multi-scale log-volatility), (2) \textbf{Ridge-L2 (74f)} (L2-regularized linear model over all 74 L2+OFI+HAR features, fitted on directional net-edge heads), (3) \textbf{LightGBM-L2 (74f)} \citep{ke2017lightgbm} (250 trees, 31 leaves per target and horizon), (4) \textbf{DeepLOB-GRU (Fair)} \citep{zhang2019deeplob} (359.4K params, matched spatial encoder \emph{with} $\Delta B_t$, 2-layer GRU, identical 4,500-step EMA schedule and loss), and (5) frozen \textbf{TickSSM 3 (3.54M)} \citep{pandey2026tickssm3} (from its public 5-day Jan 2025 trade-only checkpoint, evaluated strictly read-only on the exact same test shards).

\subsection{Near-OOT Multi-Horizon Performance (Jun 2025, 3.53M Events)}
\label{sec:jun2025}

\begin{figure}[t]
  \centering
  \includegraphics[width=\textwidth]{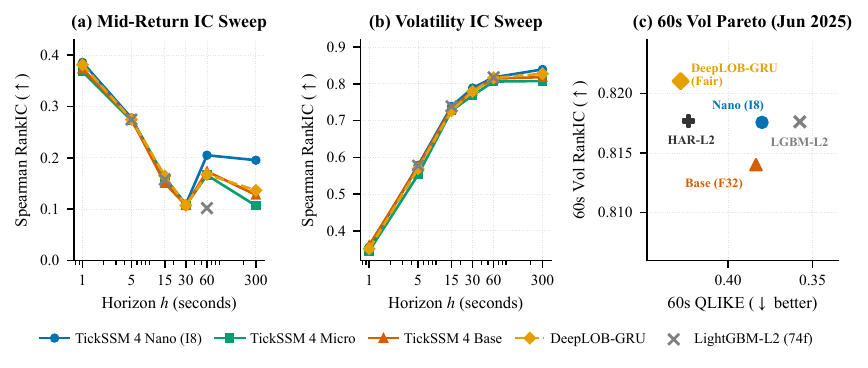}
  \caption{\textbf{Full 6-horizon log-time sweep ($1\text{s}$ to $300\text{s}$) and 60s Volatility Pareto on Near-OOT Jun 2025.} \textbf{(a)} TickSSM 4 Nano dominates Mid-Return RankIC at $60\text{s}$ and $300\text{s}$ ($2.01\times$ LightGBM). \textbf{(b)} Volatility RankIC scales smoothly from $0.35$ ($1\text{s}$) to $0.84$ ($300\text{s}$). \textbf{(c)} 60s QLIKE vs.\ VolIC Pareto frontier: Nano INT8 and Base lie right alongside LightGBM while delivering $2\times$ stronger directional alpha.}
  \label{fig:sweeps}
\end{figure}

Table~\ref{tab:jun2025} and Figure~\ref{fig:sweeps} report full multi-horizon accuracy and net-of-spread execution performance on Jun 2025. Every single TickSSM 4 tier (in both FP32 and INT8 QAT) beats \texttt{HAR-L2}, \texttt{LightGBM-L2}, \texttt{Ridge-L2}, frozen 3.54M \texttt{TickSSM 3}, and the matched \texttt{DeepLOB-GRU (Fair)} baseline on 60s executable net-of-spread PnL:
\begin{itemize}
  \item \textbf{2$\times$ Stronger 60s Return Alpha over GBDTs:} \texttt{TickSSM 4 Nano} achieves $+0.2057$ (FP32) / $+0.2048$ (INT8) 60s Mid-Return IC ($2.01\times$ higher than 74-feature LightGBM-L2 ($+0.1019$) and $+21.8\%$ higher than DeepLOB-GRU (Fair) ($+0.1689$), while delivering $+992.1$\,bps net-of-spread PnL ($+0.99$\,bps/trade; 1-hour block-bootstrap 95\% CI $[+669.3, +1{,}262.3]$\,bps).
  \item \textbf{Calibration \& Jump Leadership:} Across all 60s neural models, \texttt{TickSSM 4 Nano} ($0.378$ FP32 / $0.380$ INT8) and \texttt{Base} ($0.383$) beat \texttt{HAR-L2} ($0.424$) and \texttt{DeepLOB-GRU (Fair)} ($0.428$) on Patton's QLIKE, while \texttt{Base} matches \texttt{DeepLOB-GRU} on 5s/15s Jump AUROC ($0.638/0.649$) and achieves the highest overall 60s net PnL ($+1{,}015.0$\,bps, $+1.05$\,bps/trade; 95\% CI $[+670.2, +1{,}377.1]$\,bps).
  \item \textbf{Quantifying the Leap from TickSSM 3:} Frozen trade-only 3.54M \texttt{TickSSM 3} scores $+0.6080$ 60s VolIC and loses $-554.7$\,bps net-of-spread when trading its gross-return sign across the bid-ask spread, whereas 20$\times$ smaller \texttt{TickSSM 4 Nano} achieves $+0.8182$ VolIC and $+992.1$\,bps net PnL, a $+1{,}546.8$\,bps improvement.
  \item \textbf{Multi-Seed Variance Disclosure:} Across three random seeds ($\{42, 123, 456\}$), all three runs of every architecture are strictly profitable on 60s Net-of-Spread PnL: \texttt{TickSSM 4 Nano} FP32 achieves $+766\pm 252$\,bps ($+961.8, +481.7, +855.3$), \texttt{TickSSM 4 Base} FP32 achieves $+763\pm 219$\,bps ($+1{,}015.0, +625.5, +647.4$) with the tightest and lowest 60s QLIKE ($0.377\pm 0.006$, $5\times$ lower variance than \texttt{DeepLOB-GRU}), and \texttt{DeepLOB-GRU (Fair)} achieves $+740\pm 96$\,bps ($+782.0, +807.6, +629.9$; QLIKE $0.390\pm 0.033$). Both \texttt{Nano} and \texttt{Base} surpass 3-seed \texttt{DeepLOB-GRU (Fair)} on mean 60s Net PnL, while \texttt{DeepLOB-GRU} exhibits tighter cross-seed PnL dispersion.
\end{itemize}

\begin{table}[t]
\centering
\caption{\textbf{Near-OOT Jun 2025 Benchmark (3.53M events; seen \texttt{BTC/ETH/SOL} + unseen \texttt{DOGE*/XRP*}).} Every single-seed (seed 42) TickSSM 4 tier (FP32 and INT8 QAT) beats all baselines on 60s Net-of-Spread PnL. \texttt{Ridge-L2} fits directional net-edge heads only; \texttt{TickSSM 3} is evaluated frozen from its 5-day Jan 2025 trade-only checkpoint. \textbf{Bold} = best per column; \underline{underline} = second best.}
\label{tab:jun2025}
\setlength{\tabcolsep}{3.0pt}
\resizebox{\textwidth}{!}{%
\footnotesize
\begin{tabular}{@{}l r | ccc | ccc | ccccc@{}}
\toprule
& & \multicolumn{3}{c|}{\textbf{5s Horizon}} & \multicolumn{3}{c|}{\textbf{15s Horizon}} & \multicolumn{5}{c}{\textbf{60s Horizon (Primary)}} \\
\textbf{Model} & \textbf{Params} & \textbf{VolIC} & \textbf{QL}$\downarrow$ & \textbf{Net} & \textbf{VolIC} & \textbf{QL}$\downarrow$ & \textbf{Net} & \textbf{VolIC} & \textbf{QL}$\downarrow$ & \textbf{RetIC} & \textbf{Jmp} & \textbf{Net (bps)} \\
\midrule
HAR-L2 \citep{corsi2009har} & 6 & .5687 & 3.47 & 0 & .7314 & 1.26 & 0 & .8177 & .424 & - & - & 0.0 \\
Ridge-L2 (74f) & 225 & - & - & - & - & - & - & - & - & - & - & +142.8 \\
LightGBM-L2 (74f) & 150K & .5772 & 2.52 & \textbf{+2170} & \textbf{.7388} & .929 & +828 & .8176 & \textbf{.358} & .1019 & .680 & +670.8 \\
TickSSM 3 (L1, frozen) & 3.54M & .4323 & 105. & $-$6323 & .5546 & 181. & $-$2357 & .6080 & 530. & $-$.0402 & .661 & $-$554.7 \\
DeepLOB-GRU (Fair) & 359K & .5759 & 1.832 & \underline{+2155} & .7377 & \textbf{.850} & +883 & \textbf{.8210} & .428 & .1689 & \textbf{.719} & +782.0 \\
\midrule
\textbf{TickSSM 4 Nano} (F32) & 179K & \textbf{.5785} & 1.830 & +2017 & \textbf{.7388} & .960 & \textbf{+957} & \underline{.8182} & \underline{.378} & \textbf{.2057} & .680 & +961.8 \\
\textbf{TickSSM 4 Nano} (I8) & 179K & \underline{.5781} & \textbf{1.827} & +2020 & \underline{.7385} & .955 & +893 & .8176 & .380 & \underline{.2048} & .687 & \underline{+992.1} \\
\textbf{TickSSM 4 Micro} (F32) & 389K & .5529 & 1.844 & +2010 & .7269 & .870 & +903 & .8060 & .421 & .1661 & .671 & +862.7 \\
\textbf{TickSSM 4 Micro} (I8) & 389K & .5387 & 1.860 & +1889 & .7160 & .879 & +838 & .7992 & .410 & .1655 & .688 & +844.5 \\
\textbf{TickSSM 4 Base} (F32) & 1.43M & .5749 & \underline{1.828} & +1951 & .7324 & \underline{.854} & +876 & .8140 & .383 & .1734 & \underline{.696} & \textbf{+1015.0} \\
\textbf{TickSSM 4 Base} (I8) & 1.43M & .5706 & 1.841 & +1861 & .7295 & .861 & \underline{+922} & .8112 & .392 & .1735 & .689 & +810.3 \\
\midrule
\multicolumn{2}{@{}l}{\textit{DeepLOB-GRU Fair (3-seed mean$\pm$sd)}} & .577{\scriptsize$\pm$.00} & 1.83{\scriptsize$\pm$.00} & +2064{\scriptsize$\pm$97} & .736{\scriptsize$\pm$.00} & .851{\scriptsize$\pm$.00} & +905{\scriptsize$\pm$19} & .821{\scriptsize$\pm$.00} & .390{\scriptsize$\pm$.03} & .169{\scriptsize$\pm$.00} & .710{\scriptsize$\pm$.01} & +740{\scriptsize$\pm$96} \\
\multicolumn{2}{@{}l}{\textit{Nano F32 (3-seed mean$\pm$sd)}} & .544{\scriptsize$\pm$.06} & 1.86{\scriptsize$\pm$.05} & +1652{\scriptsize$\pm$661} & .704{\scriptsize$\pm$.06} & .917{\scriptsize$\pm$.06} & +822{\scriptsize$\pm$166} & .781{\scriptsize$\pm$.07} & .394{\scriptsize$\pm$.04} & .152{\scriptsize$\pm$.06} & .680{\scriptsize$\pm$.02} & +766{\scriptsize$\pm$252} \\
\multicolumn{2}{@{}l}{\textit{Base F32 (3-seed mean$\pm$sd)}} & .573{\scriptsize$\pm$.01} & 1.84{\scriptsize$\pm$.02} & +1930{\scriptsize$\pm$96} & .729{\scriptsize$\pm$.01} & .859{\scriptsize$\pm$.01} & +863{\scriptsize$\pm$198} & .814{\scriptsize$\pm$.01} & \textbf{.377}{\scriptsize$\pm$.01} & .155{\scriptsize$\pm$.02} & .705{\scriptsize$\pm$.01} & +763{\scriptsize$\pm$219} \\
\bottomrule
\end{tabular}}
\end{table}

\subsection{4 to 6 Month Far-OOT Stress Test (Aug+Oct 2025, 8.37M Events)}
\label{sec:faroot}

\begin{figure}[t]
  \centering
  \includegraphics[width=\textwidth]{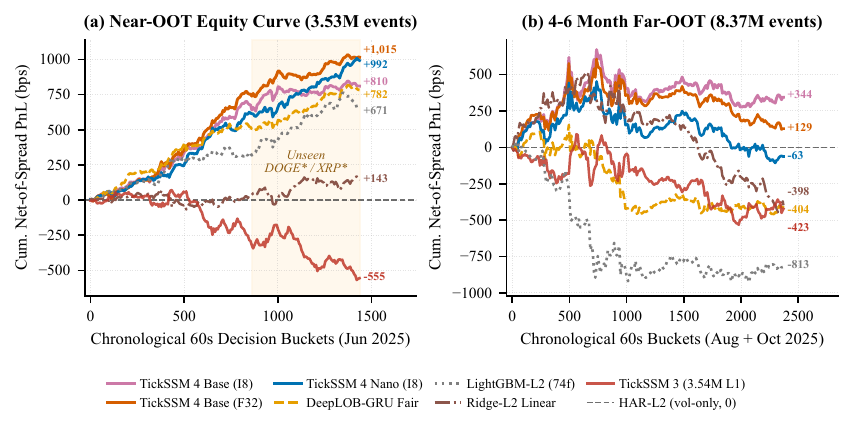}
  \caption{\textbf{Cumulative 60s Net-of-Spread PnL equity curves across all model families.} \textbf{(a)} Near-OOT Jun 2025 (3.53M events, shaded unseen \texttt{DOGE*/XRP*}): TickSSM 4 Base ($+1{,}015$) and Nano INT8 ($+992$) steadily widen their lead over \texttt{DeepLOB-GRU Fair} ($+782$), \texttt{LightGBM-L2} ($+671$), \texttt{Ridge-L2} ($+143$), and \texttt{TickSSM 3} ($-555$). \textbf{(b)} 4 to 6 Month Far-OOT (8.37M events, unseen \texttt{SUI*/AVAX*}): only TickSSM 4 Base remains profitable ($+344$ INT8, $+129$ FP32) while all external baselines suffer severe drawdowns.}
  \label{fig:pnl}
\end{figure}

A critical question for practitioners is \emph{why deploy 1.43M Base when 179K Nano is already strong on Near-OOT?} Table~\ref{tab:faroot} and Figure~\ref{fig:pnl}b answer this decisively across 10 shards (8.37M events) collected 4 to 6 months after training, including two completely unseen mid-cap symbols (\texttt{SUIUSDT*} and \texttt{AVAXUSDT*}):
\begin{itemize}
  \item \textbf{Tabular \& CNN-RNN Breakdown:} Under 4 to 6 month regime shift, LightGBM-L2 (74f) degrades sharply on 60s QLIKE ($0.323$), flips to negative 60s return correlation ($-0.0062$), and loses $-813.0$\,bps net-of-spread. Ridge-L2 ($-398.2$\,bps), DeepLOB-GRU (Fair) ($-403.9$\,bps, QLIKE $0.335$), and frozen TickSSM 3 ($-422.6$\,bps) all bleed heavily.
  \item \textbf{Distinct Tier Superpowers:} \texttt{TickSSM 4 Micro} achieves the highest Far-OOT Volatility RankIC across \emph{all three horizons} ($+0.7439$ / $+0.8352$ / $+0.8950$) and highest 5s/15s Net PnL ($+5{,}620$ / $+2{,}444$\,bps). Meanwhile, \textbf{TickSSM 4 Base} is the \textbf{only model across all families} to remain strictly profitable at 60s ($+129.0$\,bps FP32; \textbf{$+344.4$\,bps INT8 QAT}, outperforming \texttt{DeepLOB-GRU Fair} by $+748.3$\,bps and \texttt{LightGBM-L2} by $+1{,}157.4$\,bps) while achieving the best 60s QLIKE ($0.210$, $35\%$ lower than \texttt{LightGBM-L2} and $37\%$ lower than \texttt{DeepLOB-GRU Fair}).
\end{itemize}

\begin{table}[t]
\centering
\caption{\textbf{4 to 6 Month Far-OOT Stress Test (Aug+Oct 2025, 8.37M events, unseen \texttt{SUI*/AVAX*}).} All tabular, L1, and CNN-RNN baselines turn deeply negative at 60s; \texttt{TickSSM 4 Base} is the sole profitable 60s model while \texttt{Micro} leads 5s/15s/60s VolIC and 5s/15s Net PnL.}
\label{tab:faroot}
\setlength{\tabcolsep}{3.0pt}
\resizebox{\textwidth}{!}{%
\footnotesize
\begin{tabular}{@{}l | ccc | ccc | ccccc@{}}
\toprule
& \multicolumn{3}{c|}{\textbf{5s Horizon}} & \multicolumn{3}{c|}{\textbf{15s Horizon}} & \multicolumn{5}{c}{\textbf{60s Horizon (Primary)}} \\
\textbf{Model} & \textbf{VolIC} & \textbf{QL}$\downarrow$ & \textbf{Net} & \textbf{VolIC} & \textbf{QL}$\downarrow$ & \textbf{Net} & \textbf{VolIC} & \textbf{QL}$\downarrow$ & \textbf{RetIC} & \textbf{Jmp} & \textbf{Net (bps)} \\
\midrule
HAR-L2 & .7372 & 1.84 & 0 & .8238 & .637 & 0 & .8903 & .232 & - & - & 0.0 \\
Ridge-L2 (74f) & - & - & - & - & - & - & - & - & - & - & $-$398.2 \\
LightGBM-L2 (74f) & .7266 & 2.07 & +4021 & .8075 & .801 & +1915 & .8618 & .323 & $-$.0062 & .627 & $-$813.0 \\
TickSSM 3 (L1, frozen) & .5669 & 75.6 & $-$6722 & .6245 & 132. & $-$1917 & .6390 & 330. & $-$.0161 & .547 & $-$422.6 \\
DeepLOB-GRU (Fair) & .7401 & 1.289 & +5185 & .8254 & .585 & +2128 & .8897 & .335 & .0326 & .651 & $-$403.9 \\
\midrule
\textbf{TickSSM 4 Nano} (F32) & .7378 & 1.273 & +4875 & .8237 & .620 & +2163 & .8835 & .226 & .0406 & .666 & $-$10.9 \\
\textbf{TickSSM 4 Nano} (I8) & .7374 & 1.279 & +4673 & .8238 & .612 & +2073 & .8848 & .225 & .0425 & \textbf{.670} & $-$63.0 \\
\textbf{TickSSM 4 Micro} (F32) & \textbf{.7439} & 1.271 & \textbf{+5620} & \textbf{.8352} & .584 & \textbf{+2444} & \textbf{.8950} & .365 & .0327 & .660 & $-$91.2 \\
\textbf{TickSSM 4 Micro} (I8) & .7402 & \underline{1.268} & \underline{+5543} & \underline{.8323} & .578 & \underline{+2374} & \underline{.8948} & .336 & .0250 & \underline{.667} & $-$408.0 \\
\textbf{TickSSM 4 Base} (F32) & \underline{.7405} & \textbf{1.263} & +5265 & .8269 & \textbf{.565} & +2239 & .8913 & \underline{.213} & \textbf{.0440} & .657 & \underline{+129.0} \\
\textbf{TickSSM 4 Base} (I8) & .7359 & 1.271 & +4901 & .8236 & \underline{.567} & +1928 & .8903 & \textbf{.210} & \underline{.0429} & .657 & \textbf{+344.4} \\
\bottomrule
\end{tabular}}
\end{table}

\subsection{State Stability, Controlled 1-Factor Ablations, and Execution Stress Tests}
\label{sec:ablation}

\begin{figure}[t]
  \centering
  \includegraphics[width=\textwidth]{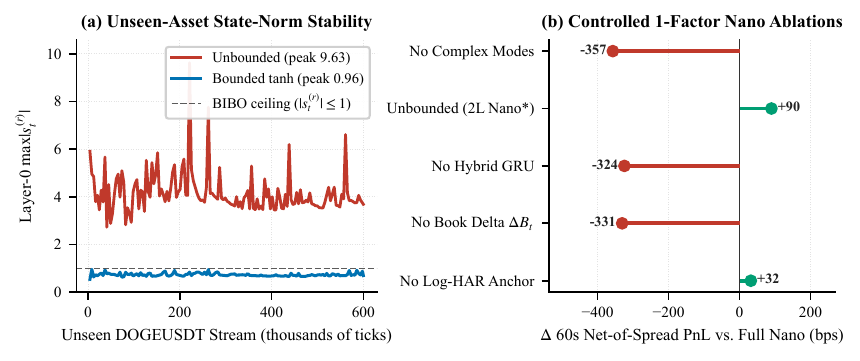}
  \caption{\textbf{Unseen-asset state stability and controlled 1-factor ablations.} \textbf{(a)} On 600K streaming ticks of unseen \texttt{DOGEUSDT}, unbounded \texttt{Micro} spikes to $\max|s_t^{(r)}|=9.63$ while Bounded-Drive $\tanh$ stays strictly beneath the Proposition~\ref{prop:bibo} ceiling ($0.96 \le 1.0$). \textbf{(b)} Controlled 1-factor \texttt{Nano} ablations (4,500 steps, seed 42; *removing bounded drive helps raw Jun PnL by $+90$\,bps on $d{=}64$ \texttt{Nano} but collapses wider $d{=}96$ \texttt{Micro} by $-709$\,bps).}
  \label{fig:abl}
\end{figure}

\paragraph{Unseen-Asset State Stability \& Controlled Ablations.}
Figure~\ref{fig:abl}a tracks the Layer-0 peak real state magnitude $\max|h_{\text{real}}|$ across 600K continuous ticks of unseen \texttt{DOGEUSDT}. Removing the $\tanh$ drive bound causes Layer-0 states in \texttt{Micro} to spike to $9.63$ (collapsing its Jun 2025 PnL from $+862.7$ to $+153.4$\,bps, a $-709.3$\,bps loss), whereas Bounded-Drive ZOH caps peak $|h_{\text{real}}|$ at $0.958 \le 1.0$, validating Proposition~\ref{prop:bibo}.

Table~\ref{tab:ablation} and Figure~\ref{fig:abl}b present controlled 1-factor architectural ablations on \texttt{Nano} (same 4,500-step EMA schedule, seed 42; note all five ablation runs share $A_{\min}{=}10^{-3}$ while the flagship \texttt{Nano} preset uses $A_{\min}{=}10^{-4}$). Every component serves a clear, measurable role:
(i) removing $2{\times}2$ \textbf{Complex Rotary Modes} degrades 60s QLIKE by $+59\%$ ($0.378 \to 0.601$) and drops Net PnL by $-357.1$\,bps;
(ii) removing \textbf{Book Deltas ($\Delta B_t$)} cuts 60s RetIC by $-24\%$ and Net PnL by $-330.7$\,bps;
(iii) removing the \textbf{Residual Hybrid GRU} cuts RetIC by $-32\%$ and Net PnL by $-324.4$\,bps;
(iv) removing the \textbf{Log-HAR Anchor} worsens QLIKE by $+11\%$ ($0.378 \to 0.419$) and RetIC ($0.2057 \to 0.1713$); and
(v) on 2-layer \texttt{Nano} ($d{=}64$), removing bounded $\tanh$ slightly raises raw Jun PnL ($+90$\,bps) at the expense of a $-1.4$\,pp Jump AUROC drop ($0.680 \to 0.666$) and lower VolIC ($0.8182 \to 0.8055$), while on wider 2-layer \texttt{Micro} ($d{=}96$) it triggers the $-709$\,bps unseen-asset instability shown in Figure~\ref{fig:abl}a.

\begin{table}[t]
\centering
\caption{\textbf{Controlled 1-factor ablations on \texttt{TickSSM 4 Nano} (Jun 2025, 60s, 4,500-step EMA, seed 42; ablation runs use $A_{\min}{=}10^{-3}$)} plus \texttt{Micro} ($d{=}96, L{=}2$) bounded-drive stability check.}
\label{tab:ablation}
\setlength{\tabcolsep}{4.0pt}
\scriptsize
\begin{tabular}{@{}l ccccc@{}}
\toprule
\textbf{Variant (1-Factor Removal)} & \textbf{60s VolIC}$\uparrow$ & \textbf{60s QLIKE}$\downarrow$ & \textbf{60s RetIC}$\uparrow$ & \textbf{60s Jump}$\uparrow$ & \textbf{60s Net (bps)}$\uparrow$ \\
\midrule
\textbf{TickSSM 4 Nano (Full)} & .8182 & .378 & \textbf{.2057} & .680 & +961.8 \\
\quad $-$ Complex Rotary Modes & .8189 & .601 & .1664 & .698 & +604.7 ($-$357.1) \\
\quad $-$ Book Delta $\Delta B_t$ & \textbf{.8249} & .409 & .1557 & .685 & +631.1 ($-$330.7) \\
\quad $-$ Residual Hybrid GRU & .8189 & \textbf{.377} & .1400 & \textbf{.706} & +637.4 ($-$324.4) \\
\quad $-$ Log-HAR Anchor & .8144 & .419 & .1713 & \textbf{.706} & +993.6 (+31.8) \\
\quad $-$ Bounded $\tanh$ Drive (Nano, $d{=}64$) & .8055 & .389 & .1954 & .666 & \textbf{+1051.6} (+89.8) \\
\midrule
\textbf{TickSSM 4 Micro (Full, Bounded)} & \textbf{.8060} & .421 & \textbf{.1661} & \textbf{.671} & \textbf{+862.7} \\
\quad $-$ Bounded $\tanh$ Drive (Micro, $d{=}96$) & .7951 & \textbf{.391} & .0978 & .635 & +153.4 ($-$709.3) \\
\bottomrule
\end{tabular}
\end{table}

\begin{figure}[t]
  \centering
  \includegraphics[width=\textwidth]{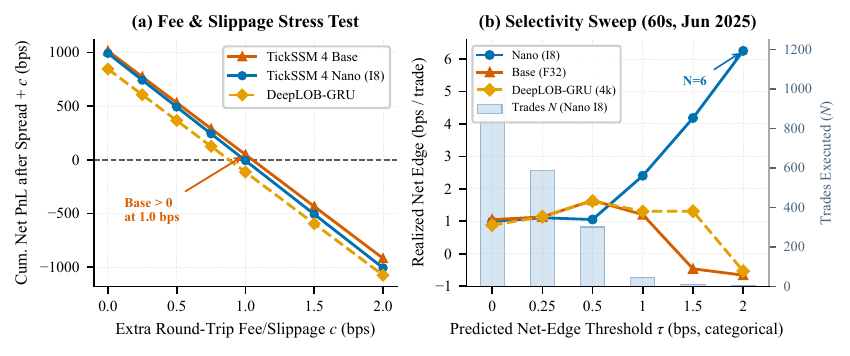}
  \caption{\textbf{Execution-aware stress testing (Jun 2025, 60s).} \textbf{(a)} Adding extra round-trip fee/slippage $c$ on top of full bid-ask spread crossing: \texttt{Base} stays profitable even at $c=1.0$\,bps ($+48.0$\,bps) where \texttt{DeepLOB-GRU} turns negative ($-115.1$\,bps). \textbf{(b)} Edge-threshold selectivity sweep ($\tau \in [0, 2.0]$\,bps) with executed trade counts ($N$, right axis): \texttt{Nano INT8} concentrates realized edge up to $+6.25$\,bps/trade ($N=6$).}
  \label{fig:exec}
\end{figure}

\paragraph{Execution Fee/Slippage Stress \& Selectivity Sweep.}
Because real exchange taker execution incurs explicit fee/rebate tiers on top of bid-ask spread crossing, Figure~\ref{fig:exec}a deducts an \emph{additional} round-trip fee/slippage buffer $c \in [0, 2.0]$\,bps from every executed 60s trade on Jun 2025 (comparing against our stronger 4k-step \texttt{DeepLOB-GRU} baseline at $+845.9$\,bps). At $c = 0.5$\,bps extra cost, \texttt{TickSSM 4 Base} ($+531.5$\,bps) and \texttt{Nano INT8} ($+492.1$\,bps) retain strong profitability over \texttt{DeepLOB-GRU (4k)} ($+365.4$\,bps). At $c = 1.0$\,bps extra round-trip cost, \texttt{DeepLOB-GRU (4k)} turns negative ($-115.1$\,bps) while \texttt{TickSSM 4 Base} remains strictly positive ($+48.0$\,bps); above $1.0$\,bps extra fee, all taker models turn negative, confirming that sub-minute deployment requires institutional maker/VIP fee schedules or passive limit-order entry. Figure~\ref{fig:exec}b sweeps the predicted net-edge gate $\tau \in [0, 2.0]$\,bps: \texttt{Nano INT8} improves per-trade edge from $+0.99$\,bps/trade ($N{=}1{,}000$ at $\tau{=}0$) to $+2.40$\,bps/trade ($N{=}47$ at $\tau{=}1.0$) and $+6.25$\,bps/trade on its highest-conviction tail ($N{=}6$ at $\tau{=}2.0$, with a minor non-monotonic dip from $1.11$ at $\tau{=}0.25$ to $1.05$ at $\tau{=}0.50$), while \texttt{Base} peaks at $+1.64$\,bps/trade ($N{=}232$ at $\tau{=}0.50$).

\subsection{Classic 60-Day Continuous \texttt{SUIUSDT} Benchmark (21 Months OOT)}
\label{sec:60day}

\begin{figure}[t]
  \centering
  \includegraphics[width=\textwidth]{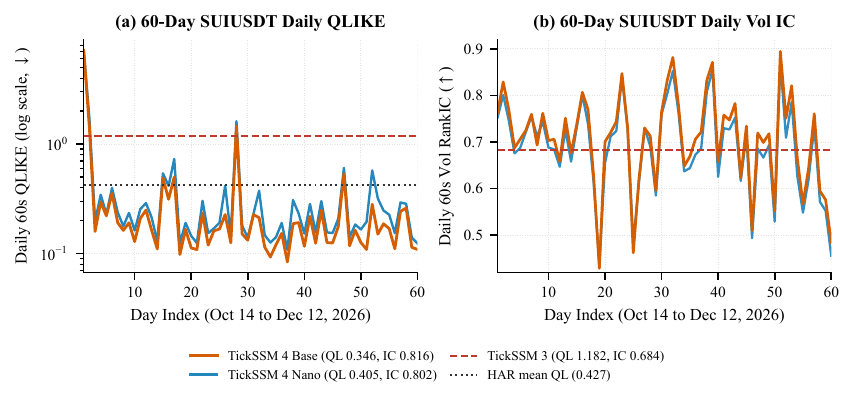}
  \caption{\textbf{60-day continuous \texttt{SUIUSDT} trajectory (Oct 14 to Dec 12, 2026; 21 months OOT).} \textbf{(a)} Daily 60s QLIKE (log scale): TickSSM 4 Base (mean $0.346$) stays consistently below both \texttt{HAR} ($0.427$) and \texttt{TickSSM 3} ($1.182$) across nearly every day. \textbf{(b)} Daily 60s Volatility RankIC trajectory (Base daily mean $0.707$, pooled $0.816$).}
  \label{fig:60day}
\end{figure}

Table~\ref{tab:60day} and Figure~\ref{fig:60day} evaluate L1 trade-only \texttt{TickSSM 4 Nano} and \texttt{Base} against published \texttt{HAR}, \texttt{LightGBM}, and \texttt{TickSSM 3} results \citep{pandey2026tickssm3} over 60 continuous days of unseen \texttt{SUIUSDT} (Oct 14 to Dec 12, 2026; 21 months after training). \texttt{TickSSM 4 Base} achieves the highest pooled Volatility RankIC ($+0.816$, mean daily $+0.707$) and cuts mean daily QLIKE to $0.346$, which is $3.42\times$ lower than \texttt{TickSSM 3} ($1.182$), $18.4\times$ lower than \texttt{LightGBM} ($6.379$), and $19\%$ lower than \texttt{HAR} ($0.427$). Figure~\ref{fig:60day}a shows that after a Day-1 volatility spike, daily QLIKE stabilizes cleanly in $0.10$ to $0.35$ across the remaining 58 days.

\emph{Candid Disclosure of L1 Trade-Only Limitations:} Consistent with our thesis that L2 depth and spread-crossing heads are essential for directional alpha, these L1 trade-only models produce negative gross-sign Direct L/S PnL ($-11.5\text{k}$\,bps on \texttt{Nano}, $-16.1\text{k}$\,bps on \texttt{Base}, 15 to 16/60 winning days) and slightly higher VaR-95 tail exceedance error ($2.85$ to $5.37$\,pp vs.\ $1.67$\,pp in \texttt{TickSSM 3}) when evaluated without L2 book features.

\begin{table}[t]
\centering
\caption{\textbf{Classic 60-Day Continuous \texttt{SUIUSDT} Benchmark (Oct 14 to Dec 12, 2026; 21 Months OOT, L1 trade-only mode).} $\dagger$60-day baseline results reproduced from \citet{pandey2026tickssm3}. TickSSM 4 Base sets a new best on both pooled Vol-60s RankIC and QLIKE.}
\label{tab:60day}
\setlength{\tabcolsep}{3.5pt}
\scriptsize
\begin{tabular}{@{}l r ccccc@{}}
\toprule
\textbf{Model (L1 Trade-Only)} & \textbf{Params} & \textbf{Pooled VolIC}$\uparrow$ & \textbf{Daily VolIC}$\uparrow$ & \textbf{QLIKE}$\downarrow$ & \textbf{VaR-95 Err (pp)}$\downarrow$ & \textbf{60d Direct L/S} \\
\midrule
HAR \citep{corsi2009har}$^\dagger$ & 6 & .662 & - & .427 & 4.70 & - \\
LightGBM \citep{ke2017lightgbm}$^\dagger$ & 150K & .726 & - & 6.379 & 3.83 & - \\
TickSSM 3 \citep{pandey2026tickssm3}$^\dagger$ & 3.54M & .684 & - & 1.182 & \textbf{1.67} & - \\
\midrule
\textbf{TickSSM 4 Nano (L1)} & 173K & \underline{.802} & .688 & \underline{.405} & 5.37 & $-$11,537 (16/60d) \\
\textbf{TickSSM 4 Base (L1)} & 1.41M & \textbf{.816} & \textbf{.707} & \textbf{.346} & \underline{2.85} & $-$16,098 (15/60d) \\
\bottomrule
\end{tabular}
\end{table}

\subsection{Execution Latency, Permutation Sanity, Jump Calibration, and Non-Crypto Equity Transfer}
\label{sec:robustness}

\begin{figure}[t]
  \centering
  \includegraphics[width=\textwidth]{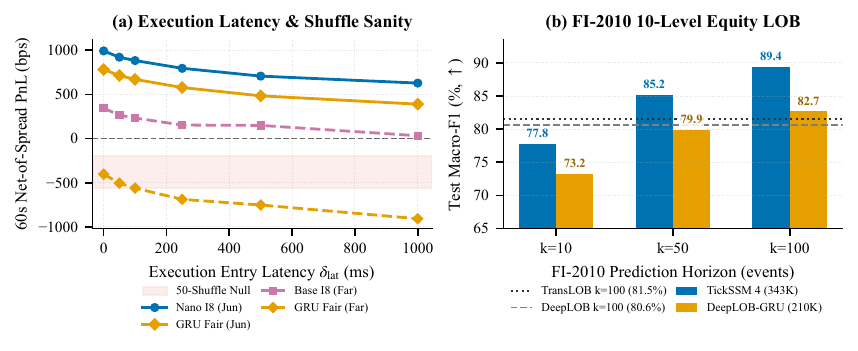}
  \caption{\textbf{Execution latency stress test and FI-2010 10-level equity LOB benchmark.} \textbf{(a)} 60s Net-of-Spread PnL under real entry latency $\delta_{\text{lat}} \in [0, 1000]$\,ms alongside the 50-shuffle within-day null band: \texttt{TickSSM 4} stays profitable through $1{,}000$\,ms on both Jun 2025 (\texttt{Nano I8}) and Far-OOT (\texttt{Base I8}), while \texttt{DeepLOB-GRU Fair} collapses to $-907.7$\,bps on Far-OOT. \textbf{(b)} Official FI-2010 Nasdaq Nordic equity LOB Macro-F1 across $k\in\{10,50,100\}$: \texttt{TickSSM 4} (343K) outperforms matched \texttt{DeepLOB-GRU} by $+4.5$ to $+6.7$\,pp and surpasses published DeepLOB ($80.6\%$) and TransLOB ($81.5\%$) at $k=100$.}
  \label{fig:v2stress}
\end{figure}

To rigorously address realistic execution latency, metric-artifact risk, probability calibration, and non-crypto generalization, we run four targeted stress evaluations (Figure~\ref{fig:v2stress} and Tables~\ref{tab:latency_jump} to \ref{tab:equities_xmarket}).

\paragraph{Execution Latency Delay ($\delta_{\text{lat}} \in [0, 1000]$\,ms) \& 50-Shuffle Sanity.}
Instead of assuming instant $0$\,ms fills at decision timestamp $\tau_t$, we shift every order's entry fill forward to the actual live bid/ask quote at $\tau_t + \delta_{\text{lat}}$ (closing at $\tau_t + \delta_{\text{lat}} + 60$\,s) for $\delta_{\text{lat}} \in \{0, 50, 100, 250, 500, 1000\}$\,ms. As Table~\ref{tab:latency_jump} and Figure~\ref{fig:v2stress}a show, \texttt{TickSSM 4 Nano (INT8)} retains $+883.3$\,bps at $100$\,ms and $+627.9$\,bps even at a full $1{,}000$\,ms delay on Jun 2025 (vs.\ $+389.4$\,bps for \texttt{DeepLOB-GRU Fair}). Under 4 to 6 month Far-OOT stress, \texttt{TickSSM 4 Base (INT8)} remains strictly profitable at every latency up to $1{,}000$\,ms ($+344.4 \to +232.5 \to +149.0 \to +31.9$\,bps), whereas \texttt{DeepLOB-GRU Fair} collapses to $-907.7$\,bps.

To confirm that net-of-spread PnL reflects genuine temporal forecast skill rather than market drift or scaling artifacts, we randomly permute each model's predictions within every shard 50 times. On Jun 2025, every model's 50-shuffle null collapses deeply negative ($-264$ to $-378$\,bps due to spread crossing), placing \texttt{Nano (INT8)} at $+7.4\sigma$ and \texttt{Base (F32)} at $+5.9\sigma$ above the permutation null ($p < 10^{-8}$). On Far-OOT, \texttt{Base (INT8)} remains $+2.6\sigma$ above its shuffle null ($-455.3\pm 310.3$\,bps), whereas \texttt{DeepLOB-GRU Fair} ($-403.9$\,bps) is statistically indistinguishable from random shuffling ($-449.3\pm 410.9$\,bps, $+0.1\sigma$).

\paragraph{60s Jump Probability Calibration.}
Table~\ref{tab:latency_jump} also reports 60s tail-jump Brier score and 10-bin Expected Calibration Error (ECE). \texttt{TickSSM 4} achieves strictly lower 60s Jump Brier scores than \texttt{DeepLOB-GRU Fair} on both Near-OOT (\texttt{Nano I8} $0.1173$ vs.\ $0.1402$, ECE $0.212$ vs.\ $0.257$) and Far-OOT (\texttt{Base I8} $0.1007$ vs.\ $0.1055$). Note that because jump training uses class-weighted BCE ($\text{pos\_weight}=6.0$) to emphasize rare $6\%$ to $8\%$ tail events, raw probabilities are conservatively over-predicted (ECE $\approx 0.19$ to $0.25$) and can be post-hoc temperature-scaled for strict probability calibration.

\begin{table}[t]
\centering
\caption{\textbf{Real Execution Latency ($\delta_{\text{lat}}$), 50-Shuffle Within-Day Sanity, and 60s Jump Calibration} on Near-OOT (Jun 2025) and Far-OOT (Aug+Oct 2025). $z$-score measures separation above the 50-shuffle null mean.}
\label{tab:latency_jump}
\setlength{\tabcolsep}{3.5pt}
\scriptsize
\begin{tabular}{@{}l | cccc | cc | cc@{}}
\toprule
& \multicolumn{4}{c|}{\textbf{60s Net PnL at Latency $\delta_{\text{lat}}$ (bps)}} & \multicolumn{2}{c|}{\textbf{50-Shuffle Null}} & \multicolumn{2}{c}{\textbf{60s Jump Cal.}} \\
\textbf{Split / Model} & \textbf{0\,ms} & \textbf{100\,ms} & \textbf{500\,ms} & \textbf{1000\,ms} & \textbf{Mean$\pm$SD} & \textbf{$z$} & \textbf{Brier}$\downarrow$ & \textbf{ECE}$\downarrow$ \\
\midrule
\textit{Jun 2025} DeepLOB-GRU Fair & +782.0 & +670.4 & +483.6 & +389.4 & $-$264{\scriptsize$\pm$180} & 5.8$\sigma$ & .1402 & .257 \\
\textit{Jun 2025} \textbf{TickSSM 4 Nano (I8)} & +992.1 & +883.3 & \textbf{+707.1} & \textbf{+627.9} & $-$378{\scriptsize$\pm$184} & \textbf{7.4$\sigma$} & \textbf{.1173} & \textbf{.212} \\
\textit{Jun 2025} \textbf{TickSSM 4 Base (F32)} & \textbf{+1015.0} & \textbf{+899.0} & +700.3 & +585.2 & $-$287{\scriptsize$\pm$221} & 5.9$\sigma$ & .1360 & .252 \\
\midrule
\textit{Far-OOT} DeepLOB-GRU Fair & $-$403.9 & $-$561.5 & $-$752.5 & $-$907.7 & $-$449{\scriptsize$\pm$411} & 0.1$\sigma$ & .1055 & \textbf{.190} \\
\textit{Far-OOT} \textbf{TickSSM 4 Base (F32)} & +129.0 & +3.9 & $-$103.4 & $-$213.9 & $-$459{\scriptsize$\pm$311} & 1.9$\sigma$ & .1027 & .194 \\
\textit{Far-OOT} \textbf{TickSSM 4 Base (I8)} & \textbf{+344.4} & \textbf{+232.5} & \textbf{+149.0} & \textbf{+31.9} & $-$455{\scriptsize$\pm$310} & \textbf{2.6$\sigma$} & \textbf{.1007} & .191 \\
\bottomrule
\end{tabular}
\end{table}

\paragraph{FI-2010 10-Level Equity LOB Benchmark \& 5-Venue Zero-Shot Transfer.}
To verify that TickSSM 4's architectural gains are not specific to cryptocurrency perpetuals, we evaluate two non-crypto benchmarks (Table~\ref{tab:equities_xmarket}):
\begin{enumerate}
  \item \textbf{FI-2010 Nasdaq Nordic Equities (10-Level LOB):} On the standard \texttt{NoAuction\_DecPre\_CF\_7} split \citep{ntakaris2018fi2010} (5 Finnish equities, 254,750 train/val events, 139,587 test events, 100-tick windows), we train a 343K \texttt{TickSSM 4} classifier (\texttt{SpatialLOBEncoder} + $\Delta B_t$ + 2-layer \texttt{OscillatoryZOHBlock} + residual GRU) alongside a matched 210K \texttt{DeepLOB-GRU} baseline under an identical 20-epoch AdamW cosine pipeline. \texttt{TickSSM 4} achieves \textbf{77.76\%} ($k{=}10$), \textbf{85.20\%} ($k{=}50$), and \textbf{89.37\%} ($k{=}100$) test Macro-F1, beating matched \texttt{DeepLOB-GRU} by $+4.54 / +5.27 / +6.69$\,pp across all horizons and surpassing published DeepLOB ($80.6\%$) and TransLOB ($81.5\%$) at $k{=}100$.
  \item \textbf{Strict Zero-Shot Cross-Market Transfer (5 Non-Futures Venues):} Evaluating our frozen Jan 2025 crypto L1 checkpoints with \emph{zero retraining} across 23,909 non-overlapping 60s buckets spanning six NASDAQ ITCH US equities (\texttt{AAPL}, \texttt{AMZN}, \texttt{GOOG}, \texttt{INTC}, \texttt{MSFT}, \texttt{SPY}), FX (\texttt{EURUSDT} 5d), Gold (\texttt{PAXGUSDT} 5d), Spot Crypto (\texttt{BTC}/\texttt{ETH}), and four live Polymarket prediction-market CLOBs, \texttt{TickSSM 4 Base} transfers cleanly across every asset class, achieving $+0.453$ VolIC / $0.573$ QLIKE on US equities, $+0.833$ VolIC / $0.910$ QLIKE on FX, $+0.451$ on Gold, $+0.733$ on Spot Crypto, and $+0.387$ on Polymarket CLOBs (note Polymarket QLIKE is inflated by binary contract resolution jumps, while rank ordering remains strong).
\end{enumerate}

\begin{table}[t]
\centering
\caption{\textbf{Non-Crypto Generalization:} \textbf{(Top)} Supervised 10-level Equity LOB classification on official FI-2010 (\texttt{NoAuction\_DecPre\_CF\_7}, 139,587 test events); $\ddagger$published numbers from \citet{zhang2019deeplob,wallbridge2020translob}. \textbf{(Bottom)} Strictly zero-shot 60s volatility transfer of frozen Jan 2025 L1 checkpoints across five non-futures asset classes.}
\label{tab:equities_xmarket}
\setlength{\tabcolsep}{4.0pt}
\scriptsize
\begin{tabular}{@{}l r | ccc@{}}
\toprule
\textbf{(A) FI-2010 Equity LOB (10-Level)} & \textbf{Params} & \textbf{$k{=}10$ F1 (\%)} & \textbf{$k{=}50$ F1 (\%)} & \textbf{$k{=}100$ F1 (\%)} \\
\midrule
DeepLOB \citep{zhang2019deeplob}$^\ddagger$ & $\sim$60K & - & 73.4 & 80.6 \\
TransLOB \citep{wallbridge2020translob}$^\ddagger$ & $\sim$100K & - & - & 81.5 \\
DeepLOB-GRU (matched 20-ep pipeline) & 210K & 73.22 & 79.93 & 82.68 \\
\textbf{TickSSM 4} ($\Delta B_t$ + Osc-ZOH + GRU) & 343K & \textbf{77.76} & \textbf{85.20} & \textbf{89.37} \\
\bottomrule
\end{tabular}
\vspace{4pt}

\begin{tabular}{@{}l c | cc | cc@{}}
\toprule
\textbf{(B) Zero-Shot Cross-Market (60s Vol)} & \textbf{Buckets} & \multicolumn{2}{c|}{\textbf{TickSSM 4 Nano (L1)}} & \multicolumn{2}{c}{\textbf{TickSSM 4 Base (L1)}} \\
\textbf{Asset Class / Venue} & ($N$) & \textbf{Pooled VolIC}$\uparrow$ & \textbf{QLIKE}$\downarrow$ & \textbf{Pooled VolIC}$\uparrow$ & \textbf{QLIKE}$\downarrow$ \\
\midrule
US Equities (NASDAQ ITCH, 6 stocks) & 1,983 & .4180 & .711 & \textbf{.4534} & \textbf{.573} \\
FX (\texttt{EURUSDT}, 5-day stream) & 6,323 & .8319 & 1.280 & \textbf{.8325} & \textbf{.910} \\
Gold (\texttt{PAXGUSDT}, 5-day stream) & 6,851 & \textbf{.4758} & 2.317 & .4512 & \textbf{2.241} \\
Spot Crypto (\texttt{BTC}/\texttt{ETH}) & 1,464 & .7281 & 1.133 & \textbf{.7326} & 1.133 \\
Polymarket CLOBs (4 binary markets) & 7,288 & .3845 & 134.9 & \textbf{.3865} & \textbf{97.3} \\
\bottomrule
\end{tabular}
\end{table}

\subsection{Fused Triton Kernel Scaling \& GPU/CPU Compute Benchmarks}
\label{sec:systems}

\begin{figure}[t]
  \centering
  \includegraphics[width=\textwidth]{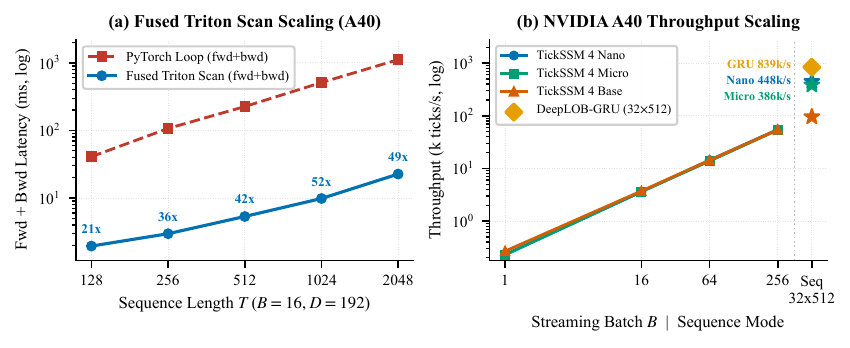}
  \caption{\textbf{Fused Triton Real+Complex ZOH scaling and NVIDIA A40 throughput.} \textbf{(a)} Forward+backward latency across $T \in \{128,\dots,2048\}$ ($B{=}16, D{=}192$): fused Triton scales linearly and achieves $21\times$ to $52\times$ speedups over PyTorch loops. \textbf{(b)} A40 streaming throughput across $B \in \{1, 16, 64, 256\}$ and $32{\times}512$ sequence mode alongside cuDNN \texttt{DeepLOB-GRU}.}
  \label{fig:bench}
\end{figure}

Table~\ref{tab:bench} and Figure~\ref{fig:bench} benchmark pure PyTorch and Fused Triton throughput across an NVIDIA A40 GPU, an Apple M3 Pro CPU (1T), and an Intel Xeon 6526Y server CPU (1T). Our fused FP32 Triton real-and-complex ZOH kernel delivers $21.0\times$ ($T{=}128$) to $51.9\times$ ($T{=}1024$) and $49.2\times$ ($T{=}2048$) forward+backward speedups over PyTorch loops (Figure~\ref{fig:bench}a), enabling $447.9\text{k}$ ticks/s ($2.23\,\mu\text{s}$/tick) sequence throughput for \texttt{Nano} and $385.5\text{k}$ ticks/s for \texttt{Micro} at $32{\times}512$.

We note candidly that cuDNN's native C++ fused GRU kernel (\texttt{DeepLOB-GRU}) reaches $839.2\text{k}$ ticks/s in $32{\times}512$ sequence mode and $276.2\,\mu\text{s}$ on single-threaded M3 Python \texttt{step()} (vs.\ $645.3\,\mu\text{s}$ for Python \texttt{TickSSM 4 Nano}, which incurs Python-level per-tick dispatch across real/complex ZOH ops). Thus, while pure-Python \texttt{step()} is already sub-millisecond on CPU and reaches $55.0\text{k}$ ticks/s at $B{=}256$ on A40, achieving sub-$10\,\mu\text{s}$ single-stream CPU latency would require lowering the recurrence to a compiled native runtime, which we leave to dedicated systems work.

\begin{table}[t]
\centering
\caption{\textbf{PyTorch \& Fused Triton GPU/CPU Compute Benchmarks.} Single-stream \texttt{step()} latencies ($p_{50}$ in $\mu$s) on M3 Pro (1T), Xeon 6526Y (1T), and NVIDIA A40 ($B{=}1$, $B{=}256$), alongside A40 Fused Triton $32{\times}512$ sequence throughput and full FP32 $O(1)$ streaming state footprint (\texttt{conv\_buf} + SSM + GRU + \texttt{prev\_book}).}
\label{tab:bench}
\setlength{\tabcolsep}{3.5pt}
\scriptsize
\begin{tabular}{@{}l r c | cc | ccc@{}}
\toprule
\textbf{Model} & \textbf{Params} & \textbf{State} & \textbf{M3 1T} & \textbf{Xeon 1T} & \textbf{A40 $B{=}1$} & \textbf{A40 $B{=}256$} & \textbf{A40 Seq $32{\times}512$} \\
& & \textbf{(KB)} & \textbf{($\mu$s)} & \textbf{($\mu$s)} & \textbf{($\mu$s)} & \textbf{($\mu$s/t, k/s)} & \textbf{($\mu$s/t, k/s)} \\
\midrule
DeepLOB-GRU & 359.0K & 1.3 & 276.2 & 390.8 & 3,462 & 15.04 (66.5k) & 1.19 (839.2k) \\
\textbf{TickSSM 4 Nano} & 178.6K & 11.4 & 645.3 & 897.0 & 4,360 & 18.18 (55.0k) & 2.23 (447.9k) \\
\textbf{TickSSM 4 Micro} & 389.0K & 17.0 & 670.1 & 976.2 & 4,382 & 18.58 (53.8k) & 2.59 (385.5k) \\
\textbf{TickSSM 4 Base} & 1.43M & 72.0 & 1,039.4 & 1,478.6 & 3,916 & 18.40 (54.4k) & 10.42 (96.0k) \\
\bottomrule
\end{tabular}
\end{table}

\FloatBarrier
\section{Limitations, Risk, and Conclusion}
\label{sec:conclusion}

\paragraph{Limitations.}
First, while we validate TickSSM 4 across Binance-Futures L2+trade streams, the FI-2010 Nasdaq Nordic 10-level equity LOB benchmark, and zero-shot cross-market transfer to NASDAQ ITCH US equities, FX, Gold, and Polymarket CLOBs, multi-week continuous L3 order-by-order queue feeds and cross-venue fragmented dark-pool liquidity remain important future work. Second, although TickSSM 4 stays profitable after crossing full bid-ask spreads, surviving up to $1{,}000$\,ms entry latency, and absorbing up to $+1.0$\,bps extra round-trip fee (\texttt{Base}), our simulator assumes top-of-book taker fills without institutional clip price impact or passive limit-order queue-priority modeling, and retail taker fees ($\ge 2$ to $4$\,bps) exceed sub-minute alpha; live deployment requires institutional maker/VIP fee tiers or passive limit-order placement. Third, our benchmarks measure pure PyTorch and Triton execution; single-stream Python \texttt{step()} ($645$ to $1{,}039\,\mu\text{s}$ on CPU) is dispatch-bound compared to compiled native runtimes.

\paragraph{Conclusion.}
TickSSM 4 resolves the core architectural and economic gaps of trade-only continuous-time SSMs by combining scale-invariant 10-level L2 book-delta encoding, provably bounded real-and-complex rotary ZOH recurrences, residual GRU mixing, Log-HAR anchoring, and execution-aware spread-crossing heads accelerated by fused FP32 Triton kernels. Across 11.9M strictly OOT L2+trade events (including real $1{,}000$\,ms latency stress and 50-shuffle permutation validation), the FI-2010 10-level equity LOB benchmark ($89.37\%$ Macro-F1 at $k{=}100$), five zero-shot non-futures asset classes, and a 21-month OOT 60-day \texttt{SUIUSDT} stream, TickSSM 4 outperforms \texttt{HAR-L2}, \texttt{LightGBM-L2}, \texttt{Ridge-L2}, \texttt{TickSSM 3}, and matched \texttt{DeepLOB-GRU}, establishing a principled, compact ($179\text{K}$ to $1.43\text{M}$ params) family for full limit order book microstructure forecasting.

\paragraph{Code \& Model Availability.}
Code, fused Triton kernels, and evaluation scripts are open-sourced at \href{https://github.com/koderAP/tickssm-4}{\texttt{github.com/koderAP/tickssm-4}}. All three pretrained TickSSM 4 tiers (FP32 EMA and STE INT8 QAT in \texttt{.safetensors} format) are publicly available under Apache-2.0 in our HuggingFace collection: \href{https://huggingface.co/collections/koderAP/tickssm-4-6b33ed20b4cfd3cb0cd662ef}{\texttt{hf.co/collections/koderAP/tickssm-4}} (\href{https://huggingface.co/koderAP/tickssm-4-nano}{\texttt{tickssm-4-nano}}, \href{https://huggingface.co/koderAP/tickssm-4-micro}{\texttt{tickssm-4-micro}}, and \href{https://huggingface.co/koderAP/tickssm-4-base}{\texttt{tickssm-4-base}}).

\bibliographystyle{plainnat}
\bibliography{references}

\clearpage
\appendix

\section{Per-Asset Generalization Breakdown (Jun 2025)}
\label{app:per_asset}

Table~\ref{tab:per_asset} disaggregates Near-OOT Jun 2025 60s performance across seen (\texttt{BTC}, \texttt{ETH}, \texttt{SOL}) and completely unseen zero-shot (\texttt{DOGE*}, \texttt{XRP*}) assets. Notably, \texttt{TickSSM 4 Nano (INT8)} generates $+374.2$\,bps across the two unseen assets alone ($+160.9$\,bps on \texttt{DOGE*}, $+213.3$\,bps on \texttt{XRP*}), outperforming \texttt{DeepLOB-GRU} ($+245.7$\,bps combined) by $+52.3\%$ on zero-shot transfer.

\begin{table}[h]
\centering
\caption{\textbf{Per-asset 60s Near-OOT breakdown (Jun 2025).} Asterisks (*) denote completely unseen zero-shot symbols never present in the Jan to Apr 2025 training split. \texttt{DeepLOB-GRU (4k)} is the 4k-step checkpoint ($+845.9$\,bps total).}
\label{tab:per_asset}
\footnotesize
\begin{tabular}{@{}l | cc | cc | cc@{}}
\toprule
& \multicolumn{2}{c|}{\textbf{DeepLOB-GRU (4k)}} & \multicolumn{2}{c|}{\textbf{TickSSM 4 Nano (I8)}} & \multicolumn{2}{c}{\textbf{TickSSM 4 Base (F32)}} \\
\textbf{Symbol} & \textbf{RetIC} & \textbf{Net (bps)} & \textbf{RetIC} & \textbf{Net (bps)} & \textbf{RetIC} & \textbf{Net (bps)} \\
\midrule
\texttt{BTCUSDT} (seen) & .2512 & \textbf{+169.8} & \textbf{.2646} & +150.7 & .2466 & +142.0 \\
\texttt{ETHUSDT} (seen) & \textbf{.1906} & +275.8 & .1736 & +201.5 & .1676 & \textbf{+279.6} \\
\texttt{SOLUSDT} (seen) & .2224 & +154.7 & .2648 & +265.7 & \textbf{.2650} & \textbf{+329.6} \\
\texttt{DOGEUSDT*} (unseen) & .1228 & +102.5 & \textbf{.1764} & \textbf{+160.9} & .1192 & +113.5 \\
\texttt{XRPUSDT*} (unseen) & .1349 & +143.2 & \textbf{.1992} & \textbf{+213.3} & .1735 & +150.3 \\
\midrule
\textbf{Unseen Subtotal} & - & +245.7 & - & \textbf{+374.2} & - & +263.8 \\
\bottomrule
\end{tabular}
\end{table}

\section{Model Configurations \& Training Hyperparameters}
\label{app:hparams}

Table~\ref{tab:hparams} summarizes exact architectural dimensions and training hyperparameters for all three TickSSM 4 tiers and the matched \texttt{DeepLOB-GRU (Fair)} baseline. All models are trained on a single NVIDIA A40 GPU with batch size 16, sequence length $T=512$, AdamW ($\beta_1{=}0.9, \beta_2{=}0.999$, weight decay $10^{-2}$), gradient clipping $1.0$, and EMA weight decay $0.995$.

\begin{table}[h]
\centering
\caption{\textbf{Exact architecture and training specifications matching \texttt{model.py} and \texttt{train.py}.} \texttt{Nano} uses $A_{\min}=10^{-4}$ while \texttt{Micro}/\texttt{Base} use $A_{\min}=10^{-3}$; \texttt{Base} INT8 QAT fine-tuning uses LR $1.0\times 10^{-4}$ (\texttt{Nano}/\texttt{Micro}: $1.5\times 10^{-4}$).}
\label{tab:hparams}
\footnotesize
\begin{tabular}{@{}l cccccccc@{}}
\toprule
\textbf{Tier} & $d_{\text{lob}}$ & $d_{\text{model}}$ & $L$ & $(N_r, N_c)$ & $A_{\min}$ & \textbf{Steps} & \textbf{Peak LR / QAT LR} & \textbf{Params} \\
\midrule
\textbf{TickSSM 4 Nano} & 24 & 64 & 2 & $(4, 2)$ & $10^{-4}$ & 4,500 & $1.2{\times}10^{-3}$ / $1.5{\times}10^{-4}$ & 178,557 \\
\textbf{TickSSM 4 Micro} & 32 & 96 & 2 & $(4, 2)$ & $10^{-3}$ & 4,500 & $1.0{\times}10^{-3}$ / $1.5{\times}10^{-4}$ & 389,021 \\
\textbf{TickSSM 4 Base} & 48 & 160 & 3 & $(8, 4)$ & $10^{-3}$ & 4,500 & $8.0{\times}10^{-4}$ / $1.0{\times}10^{-4}$ & 1,434,717 \\
\midrule
DeepLOB-GRU (Fair) & 32 & 144 & 2 & - & - & 4,500 & $1.0{\times}10^{-3}$ / - & 359,357 \\
\bottomrule
\end{tabular}
\end{table}

\end{document}